\documentclass[aps,twocolumn,prd,superscriptaddress,nofootinbib]{revtex4-2}

\usepackage[utf8]{inputenc}

\usepackage{amsmath}
\usepackage{bbm}
\usepackage{mathtools}
\usepackage{amsfonts}
\usepackage{mathrsfs}
\usepackage{bm}
\usepackage{slashed}
\usepackage{tensor}
\usepackage{bbold}
\usepackage{MnSymbol}
\usepackage{textcomp}
\usepackage[export]{adjustbox}

\usepackage{graphicx}
\usepackage{float}
\usepackage{color}
\usepackage{array}
\usepackage[abs]{overpic}

\usepackage{placeins}

\usepackage{makecell}
\usepackage{subcaption}

\usepackage{xspace}
\usepackage{siunitx}
\usepackage{xfrac}
\usepackage{hyperref}
\usepackage[nameinlink]{cleveref}
\usepackage{appendix}
\usepackage{adjustbox}

\newcommand{\pp}{\boldsymbol{p}}

\usepackage{tikz}
\usetikzlibrary{shapes, arrows}
\tikzstyle{roundbox} = [rectangle, draw, text centered, rounded corners, 
minimum height=2em, minimum width=2em, draw=black, fill=blue!10]
\tikzstyle{process} = [rectangle, draw, minimum height=1em, 
minimum width=3em, text centered, draw=black, fill=green!10]
\tikzstyle{integration} = [ellipse, draw, text centered, minimum height=1em, 
minimum width=3em, draw=black, fill=red!10]

\usepackage{xifthen}
\usepackage{xcolor}
\hypersetup{
	colorlinks,
	linkcolor={red!75!black},
	citecolor={blue!75!black},
	urlcolor={blue!75!black}
}

\usepackage{booktabs}
\usepackage{multirow}

\newcolumntype{C}{>{$}c<{$}}
\AtBeginDocument{
	\heavyrulewidth=.08em
	\lightrulewidth=.05em
	\cmidrulewidth=.03em
	\belowrulesep=.65ex
	\belowbottomsep=0pt
	\aboverulesep=.4ex
	\abovetopsep=0pt
	\cmidrulesep=\doublerulesep
	\cmidrulekern=.5em
	\defaultaddspace=.5em
}

\makeatletter
\def\l@subsubsection#1#2{}
\makeatother

\graphicspath{{./figures/}}

\newcommand{\gettitle}{Universal scaling dynamics in driven relativistic scalar fields far from equilibrium}

\newcommand{\getHeidelbergAffiliation}{\affiliation{Institut f{\"u}r Theoretische Physik, Universit{\"a}t Heidelberg, Philosophenweg 16, 69120 Heidelberg, Germany}}
\newcommand{\getEMMIAffiliation}{\affiliation{ExtreMe Matter Institute EMMI, GSI, Planckstr. 1, 64291 Darmstadt, Germany}}
\newcommand{\getTueffiliation}{\affiliation{Institut f\"ur Theoretische Physik, Universit\"at T\"ubingen, Auf der Morgenstelle 14, 72076 T\"ubingen, Germany}}
\newcommand{\getFrankfurtAffiliation}
{\affiliation{Institut f{\"u}r Theoretische Physik, Goethe-Universit{\"a}t Frankfurt am Main, Max-von-Laue-Stra{\ss}e 1, 60438 Frankfurt am Main, Germany}}
\newcommand{\getBielefeldAffiliation}
{\affiliation{Fakultät für Physik, Universität Bielefeld, Universitätsstraße 4, 33615 Bielefeld, Germany}}

\hypersetup{
	pdftitle={\gettitle},
	pdfauthor={de Jonge, Noel, Pawlowski, Sattler},
	pdfkeywords={classical statistical, O(N) model},
	bookmarksopen=true,
	bookmarksopenlevel=2,
	bookmarksnumbered=true
}

\begin{document}

\title{\gettitle}

\author{Vilija de Jonge}
\getHeidelbergAffiliation
\getFrankfurtAffiliation
\author{Viktoria Noel}
\getHeidelbergAffiliation
\getTueffiliation
\author{Jan M. Pawlowski}
\getHeidelbergAffiliation
\getEMMIAffiliation
\author{Franz R. Sattler}
\getBielefeldAffiliation

\begin{abstract}
We investigate the robustness of far-from-equilibrium universality in a periodically driven relativistic $O(2)$ scalar field theory in $d=2+1$ dimensions.
Using classical-statistical lattice simulations, we start from overoccupied initial conditions, which give rise to self-similar inverse particle transport characteristic of nonthermal fixed points.
We then introduce a periodic parametric drive acting on a shell of momentum modes and vary the driving frequency.
Away from a narrow window of driving frequencies, we find that the universal scaling dynamics remains remarkably robust.
Within this window, which lies close to the parametric resonance of the driven modes, the scaling behaviour breaks down.
Close to resonance, the drive depletes the infrared modes, and the system settles into a nonthermal stationary state. 
Depending on the driving frequency, this depletion is either gradual or so rapid that the system appears to enter the stationary state directly.
Real-space configurations in this regime show no evidence of coarsening or large-scale structure formation, in contrast to the scaling regime.
We interpret our results in terms of a kinetic picture in which the drive strongly excites and detunes the driven modes, and interactions carry this perturbation into the infrared, where scattering depletes the quasicondensate instead of feeding it.
These findings demonstrate how coherent driving can be used to selectively probe and control nonequilibrium universality in quantum many-body systems.
\end{abstract}

\maketitle



\section{Introduction}
In both quantum and classical many-body physics, universality is a central concept that explains how diverse physical systems can exhibit the same large-scale behaviour, regardless of their microscopic details \cite{wilson1971renormalization, wilson1971renormalization2}.
It provides a powerful framework for understanding phenomena near thermal equilibrium, especially at second-order phase transitions, where systems exhibit critical behaviour governed by long-range correlations and scale invariance \cite{Hohenberg:1977ym}. 
The concept of universality has also been extended to systems far from equilibrium, where it emerges in a range of dynamical phenomena such as wave turbulence \cite{Frisch1995a, Zakharov1992a}, coarsening dynamics \cite{Bray1994a.AdvPhys.43.357}, and dynamical phase transitions \cite{Heyl:2017blm}, each exhibiting characteristic scaling behaviour that is largely independent of microscopic details.

In the context of isolated quantum many-body systems, \textit{nonthermal fixed points} \cite{Berges:2008wm, Berges:2008sr, Mikheev:2018adp, Schmied:2018upn, Noel:2026clb, Berges:2026ogq} have been identified as self-similar attractor solutions that emerge for a wide range of initial conditions and play a central role in far-from-equilibrium universal dynamics. 
These are characterised by the self-similar transport of conserved charges redistributing the initial modes across momentum scales. 
Remarkably, this form of universal behaviour arises without the fine-tuning of external parameters and emerges dynamically instead throughout the evolution of the system. 
A notable manifestation of this is found in quenched many-body systems, investigated in both relativistic \cite{Gasenzer:2011by, Berges:2012us, Berges:2013eia, Ewerz:2014tua, Maraga2015AgingCoarsening, Moore:2015adu, Berges:2016nru, Boguslavski:2019fsb, Mace:2019cqo, Shen:2019jhl, Marijan:2025zao, Noel:2023oyz} and nonrelativistic models \cite{Nowak:2011sk, Schole:2012kt, Karl:2013kua, Hofmann2014CoarseningDynamicsBinary, Karl:2016wko, Schachner:2016frd, Williamson2016CoarseningDynamics, Deng:2018xsk, Schmied:2018osf, Bhattacharyya:2019ffv, Mikheev:2024pur, Dolgirev:2019rua, Schmied:2019abm, Gresista:2021qqa, Rodriguez-Nieva:2021okd, Heinen:2022rew, Siovitz:2023ius, Rasch:2025hth, Rasch:2025kna, Liang:2025uvs}, where dynamical scaling governs the time evolution. 
In these settings, the correlation functions exhibit self-similar scaling in both space and time, characterised by universal exponents and scaling functions that are largely insensitive to the specific details of the initial state.
Such dynamical scaling behaviour has also been experimentally observed in ultracold atomic gases, following quenches into far-from-equilibrium regimes \cite{Prufer:2018hto, Glidden:2020qmu, Erne:2018gmz, garcia2022universal, lannig2023observation, Eigen:2018noq, Huh:2023xso}.

Nonthermal fixed points are relevant for systems across a wide range of energies, spanning from ultracold gases \cite{Eisert:2014jea} over heavy-ion collisions \cite{Schlichting:2019abc, Berges:2020fwq} to the early universe \cite{Micha:2002ey, Micha:2004bv}.
The universality classes are often large and encompass a much wider range of systems than those at equilibrium, including systems with different symmetries. 
For instance, relativistic and nonrelativistic $O(N)$ symmetric scalar fields for any number of field components $N$ have been found to share a universality class \cite{PineiroOrioli:2015cpb}, and scalar and gauge fields have been found to form another one \cite{Berges:2014bba}. 

\begin{figure*}[!ht]
 \centering
    \begin{subfigure}[c]{0.294\textwidth}
        \raggedleft
        \includegraphics[width=0.66\linewidth]{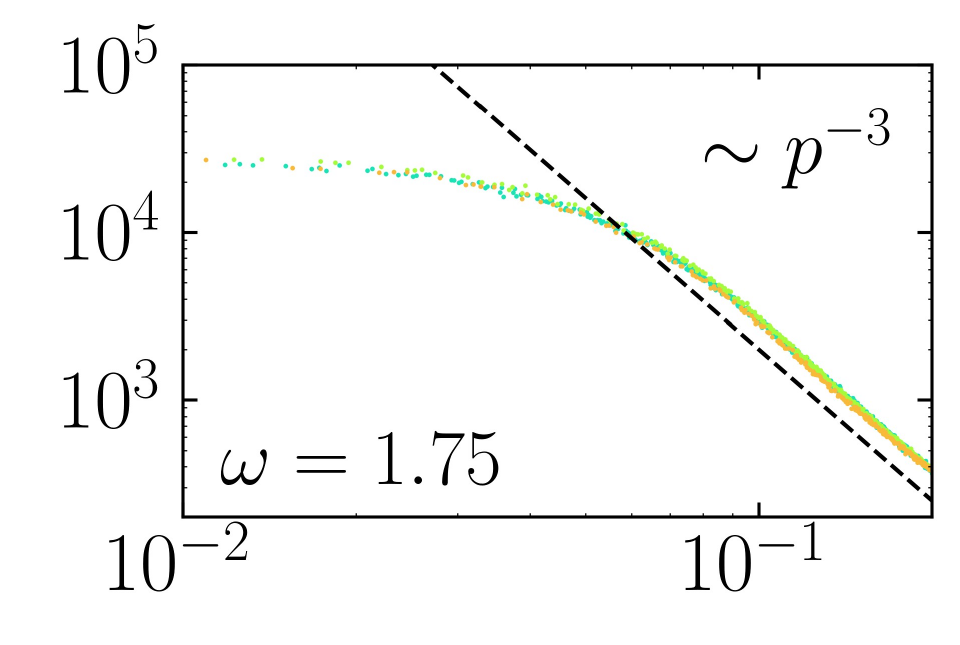}\hspace*{0.11\linewidth}
    \end{subfigure}\hfill
    \begin{subfigure}[c]{0.460\textwidth}
        \centering
        \includegraphics[width=\linewidth]{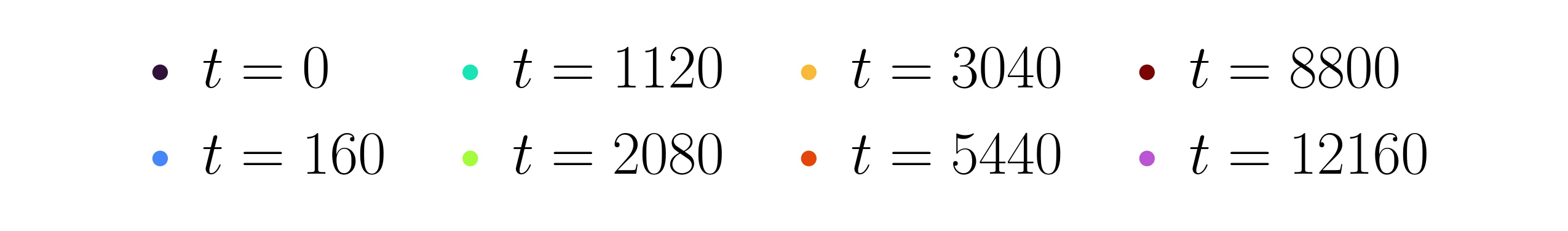}
    \end{subfigure}\hfill
    \begin{subfigure}[c]{0.230\textwidth}
        \raggedright
        \includegraphics[width=0.84\linewidth]{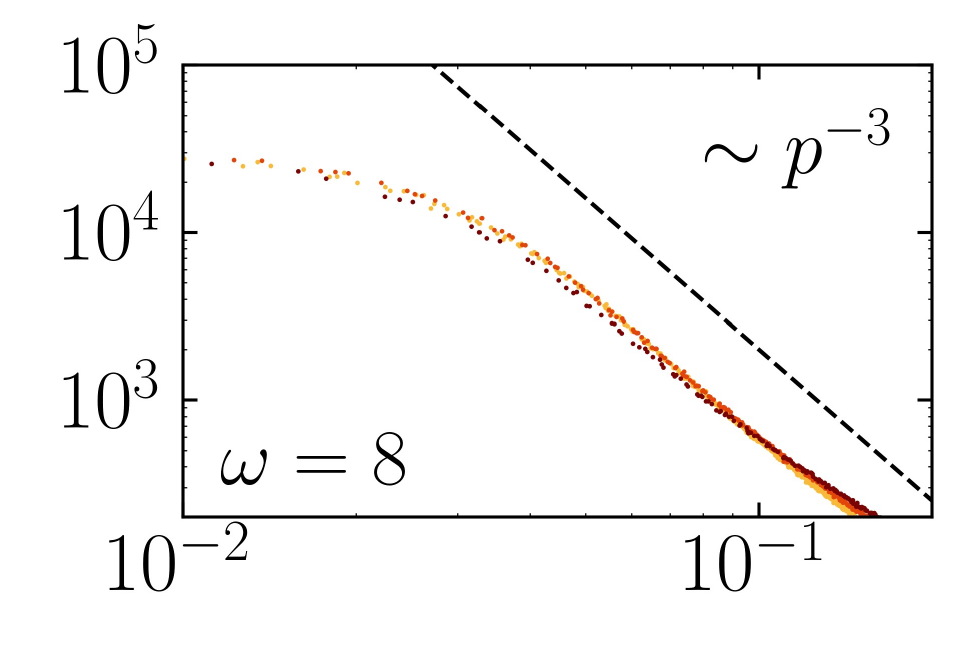}
    \end{subfigure}
    \par\vspace{-0.5ex}
    \begin{subfigure}[t]{.294\textwidth}
        \centering
        \adjustbox{trim={.016\width} {0.04\height} {0.030\width} {0.04\height},clip,width=\linewidth}{\includegraphics{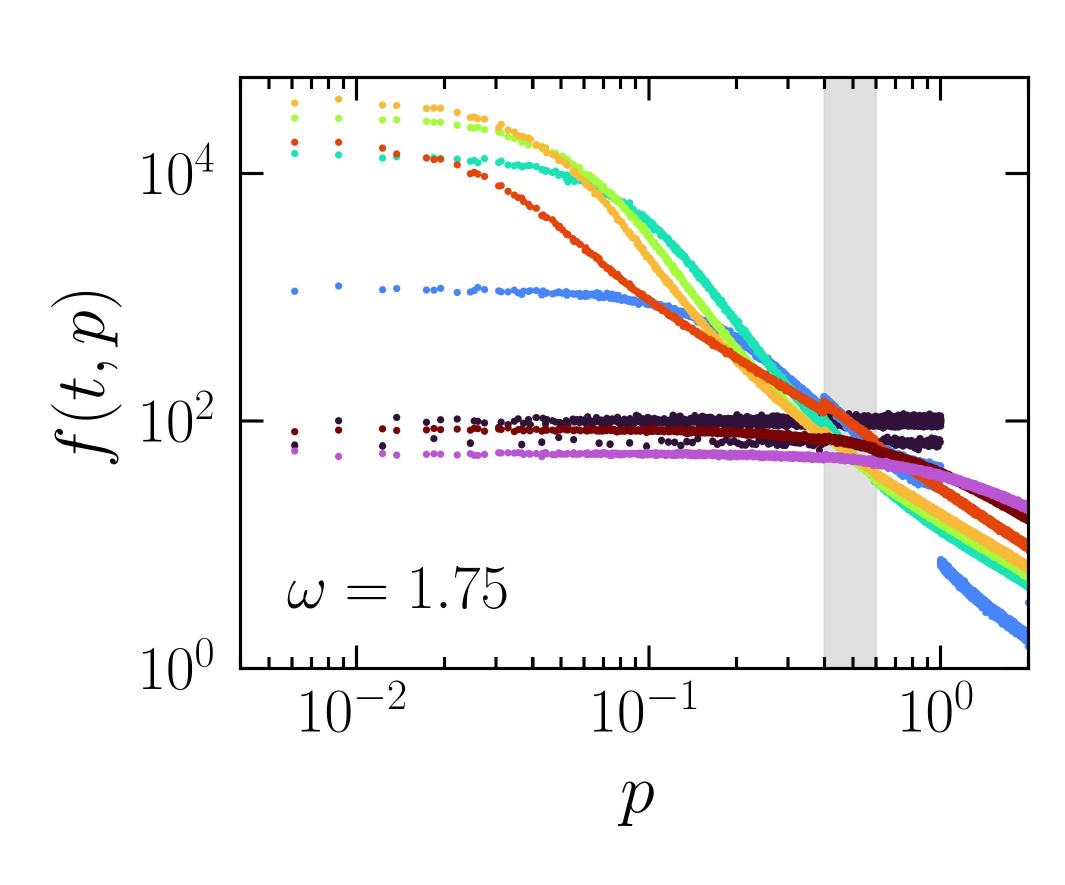}}
        \caption{(Transient) infrared cascade}
        \label{fig:occ-1p75}
    \end{subfigure}\hfill
    \begin{subfigure}[t]{.230\textwidth}
        \centering
        \adjustbox{trim={.222\width} {0.04\height} {0.030\width} {0.04\height},clip,width=\linewidth}{\includegraphics{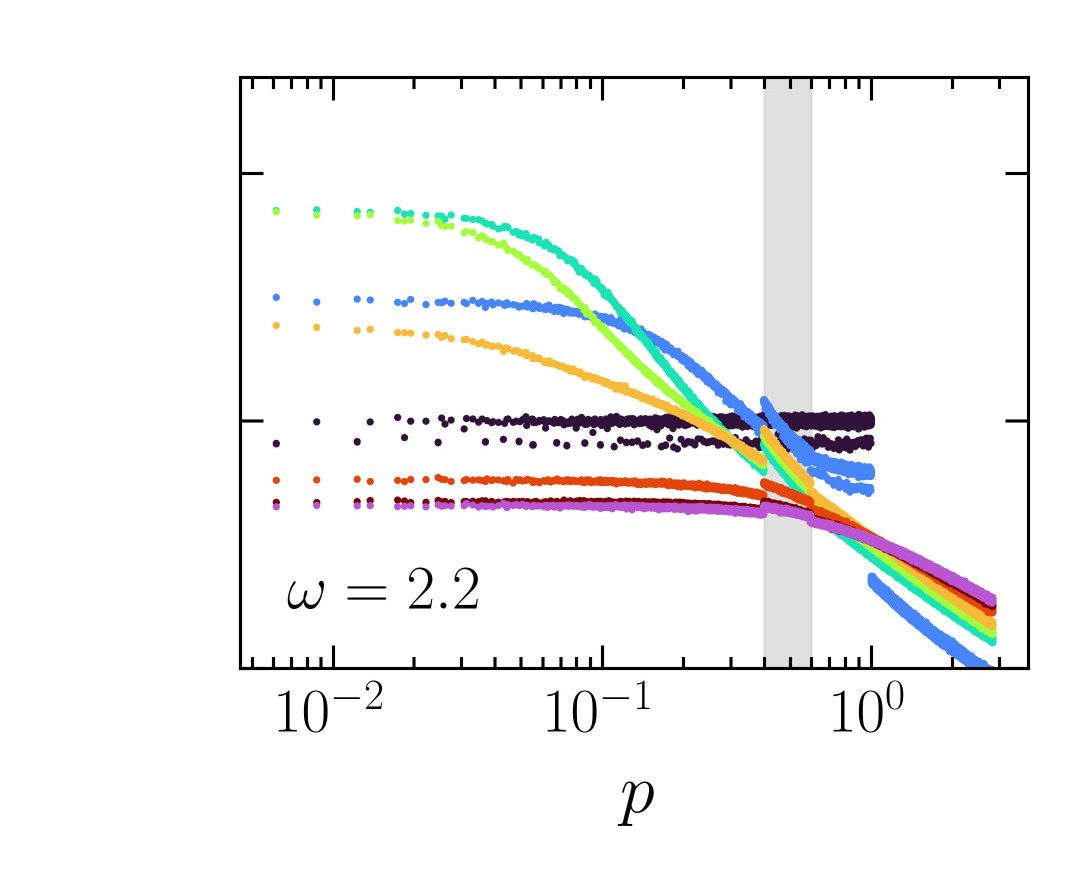}}
        \caption{Infrared depletion}
        \label{fig:occ-2p2}
    \end{subfigure}\hfill
    \begin{subfigure}[t]{.230\textwidth}
        \centering
        \adjustbox{trim={.222\width} {0.04\height} {0.030\width} {0.04\height},clip,width=\linewidth}{\includegraphics{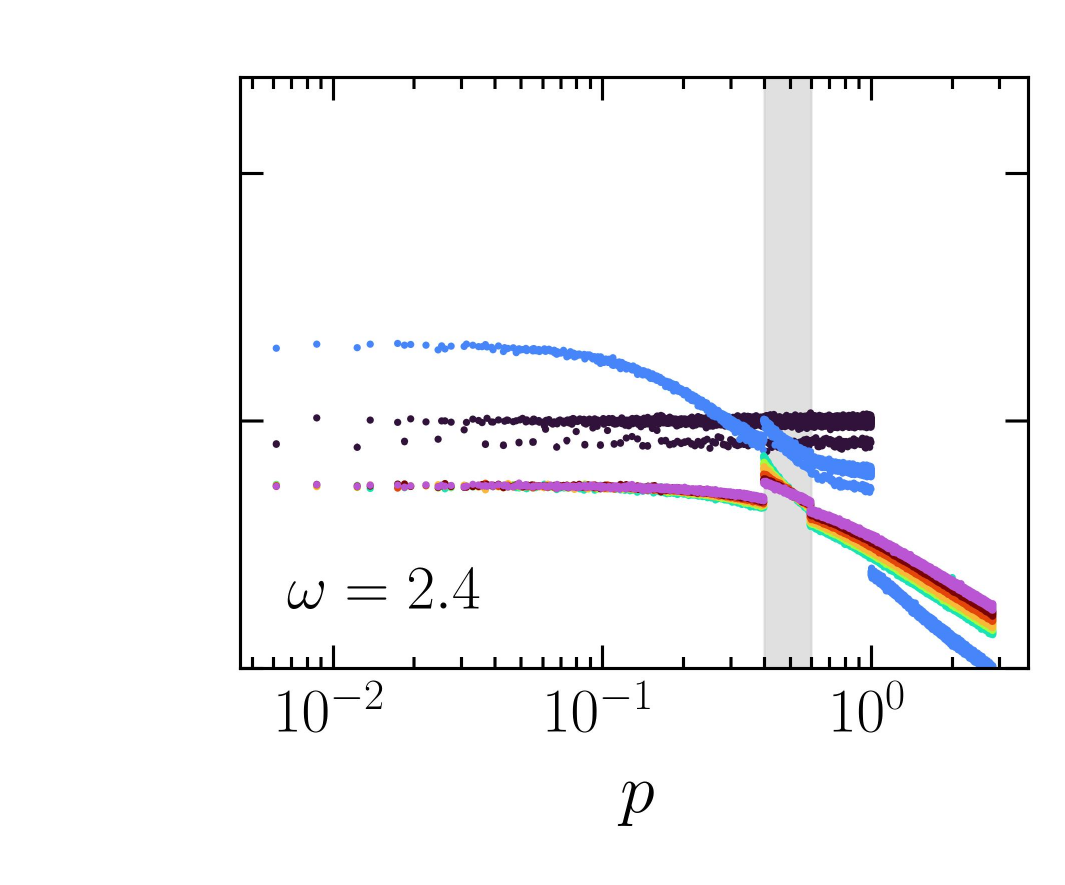}}
        \caption{Stationary state}
        \label{fig:occ-2p4}
    \end{subfigure}\hfill
    \begin{subfigure}[t]{.230\textwidth}
        \centering
        \adjustbox{trim={.222\width} {0.04\height} {0.030\width} {0.04\height},clip,width=\linewidth}{\includegraphics{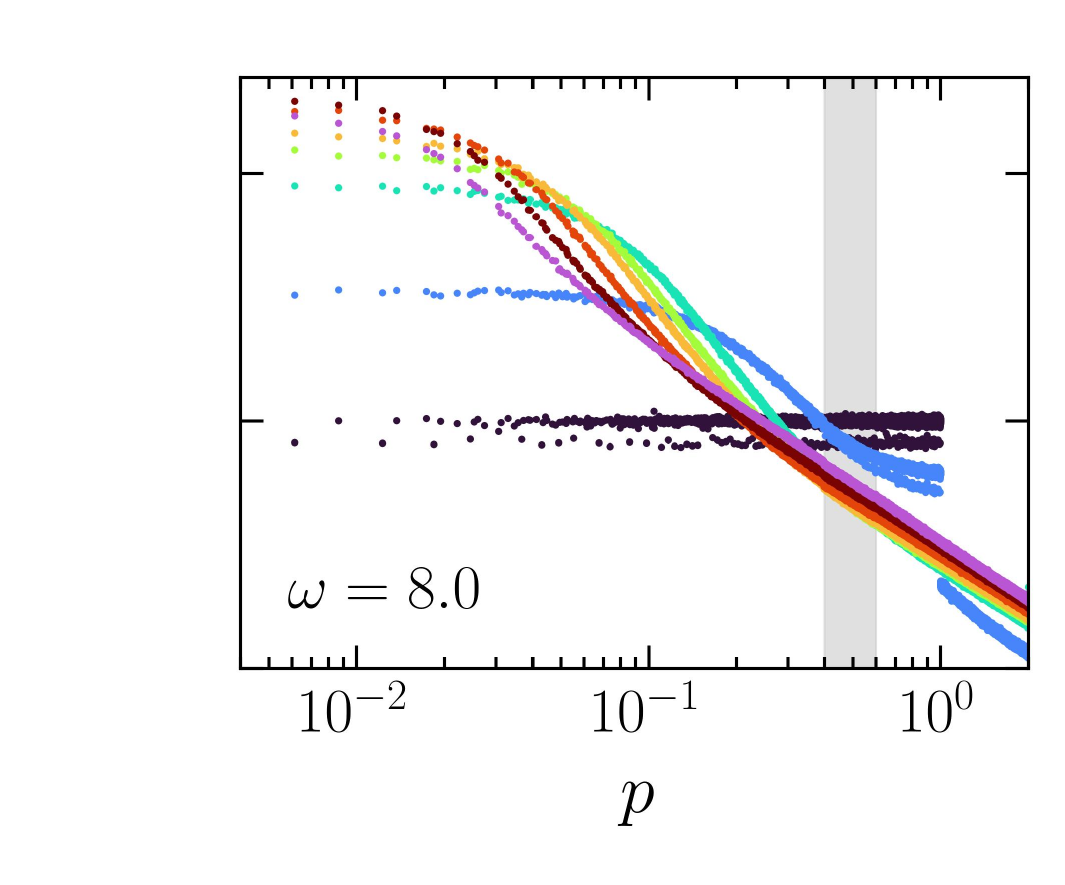}}
        \caption{Infrared cascade}
        \label{fig:occ-8}
    \end{subfigure}
\caption{Time evolution of the occupation number distribution $f(t,p)$ for a two-component relativistic scalar field theory in two spatial dimensions, under a parametric drive of the shell $0.4\,Q\le p\le 0.6\,Q$ (grey band) with amplitude $A=m^2$, for four driving frequencies. Colours indicate the time as given in the legend. Momenta, times and frequencies are given in units of $Q$.
\subref{fig:occ-1p75}: For $\omega = 1.75\,Q$, below the resonance window, the system initially exhibits the inverse particle cascade, with the self-similar collapse shown in the inset, before the infrared occupation decreases at late times, $t \gtrsim 5000\,Q^{-1}$.
\subref{fig:occ-2p2}: For $\omega = 2.2\,Q$, the infrared occupation decreases by more than two orders of magnitude, while the tail at higher momenta grows.
\subref{fig:occ-2p4}: For $\omega = 2.4\,Q$, the depletion is so rapid that the distribution appears stationary over the time range shown.
\subref{fig:occ-8}: Far above resonance, $\omega = 8\,Q$, the drive has no significant effect on the infrared, and the inverse particle cascade proceeds as in the isolated system; the inset shows the rescaled distributions according to \labelcref{eq:selfsimilar}.\hspace*{\fill}}
        \label{fig:resonantb}
\end{figure*}

While nonthermal fixed points have been predominantly studied in isolated systems, any realistic system will inevitably experience some degree of coupling to its environment. 
In this context, a natural and largely open question is how robust dynamical scaling remains when subject to external perturbations such as noise, dissipation, or coherent driving.
First steps in this direction have been taken through stability analyses of nonthermal fixed points \cite{Mikheev:2022fdl, Preis:2022uqs}, which examine how perturbations may destabilise or deform scaling solutions.
Furthermore, in contrast to isolated systems, research into driven-dissipative quantum systems has uncovered novel dynamical universality classes extending beyond the standard classification of equilibrium phase transitions \cite{Sieberer2013DynamicalCritical}.
It has also been demonstrated that periodically driven ultracold quantum gases can exhibit a novel form of cyclic hydrodynamic attractor behaviour \cite{Mazeliauskas:2018yef}.
Recent studies exploring quenched systems subject to external driving or disorder revealed that even in such perturbed settings, universal behaviour can persist in modified forms \cite{Gliott:2024rwp, Martirosyan:2023mml}. 
Notably, in a periodically driven and disordered Bose gas, a subdiffusive scaling regime has been identified, also experimentally with ultracold atomic gases \cite{Martirosyan:2023mml}, in which energy spreads across momentum space more slowly than in the undriven case.

The paper is organised as follows: In \Cref{sec:outline}, we summarise our main results.
\Cref{sec:clas-stat} describes the classical-statistical lattice simulations and introduces our observables.
In \Cref{sec:driven-sec}, we review the kinetic description and the self-similar infrared cascade typically associated with nonthermal fixed points.
\Cref{sec:StationaryDynamics} discusses the new regimes that emerge when the drive is close to the parametric resonance of the driven shell, and we conclude in \Cref{sec:concl}.

\begin{figure}[hb]
        \includegraphics[width=\columnwidth]{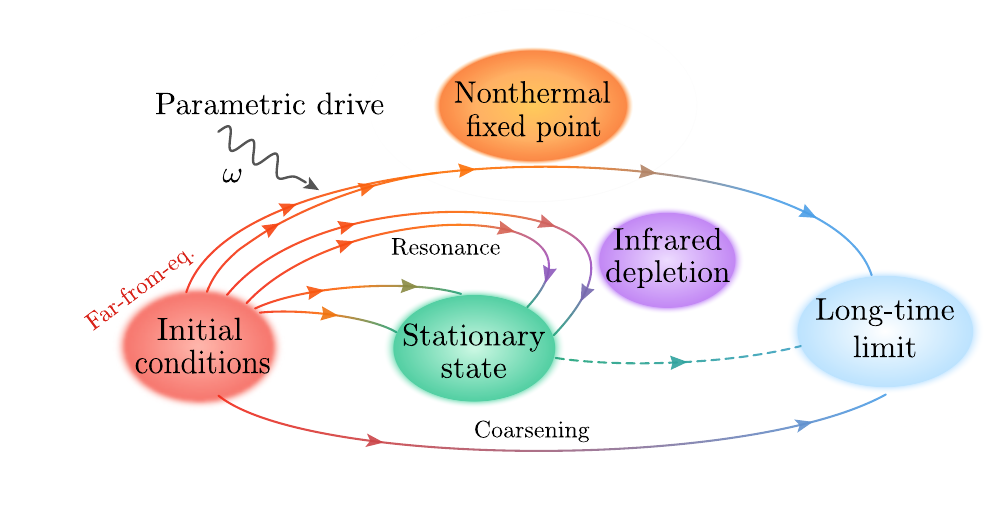}
        \caption{Schematic of the driven dynamics. Off resonance, far-from-equilibrium initial conditions approach the nonthermal fixed point, with self-similar transport and coarsening. Close to resonance, the scaling breaks down and the system settles into a stationary state, either directly or after a transient infrared depletion. Continuous energy injection eventually drives the system towards its long-time limit.\hspace*{\fill}}  
        \label{fig:NTFP-driven}
\end{figure}

\section{Outline of results}
\label{sec:outline}

We subject a relativistic $O(2)$ scalar field theory in $2+1$ dimensions, prepared in a state with large occupation numbers up to a characteristic momentum scale $Q$, to a periodic parametric drive acting on a selected shell of momentum modes, $0.4\,Q\le|\pp|\le 0.6\,Q$.
The question we then investigate is whether the self-similar scaling associated with nonthermal fixed points survives the drive, and which new phenomena emerge when it does not.
Our central observable is the occupation number distribution of the bosonic modes,
\begin{align}
    f(t,\pp) = \frac{1}{NV}\sqrt{\sum_{a} \big\langle |\phi_a(t,\pp)|^2 \big\rangle \sum_{b} \big\langle |\pi_b(t,\pp)|^2 \big\rangle}\,,
    \label{eq:distr-outline}
\end{align}
where $\phi_a(t,\pp)$ and $\pi_a(t,\pp)$ are the Fourier components of the field and its conjugate momentum, $N=2$ is the number of field components, $V$ is the volume, and $\langle\cdot\rangle$ denotes the average over classical-statistical realisations.
Here and in the following, $p \equiv |\pp|$ denotes the magnitude of the momentum.
For weakly interacting quasiparticles, $f(t,\pp)$ counts the number of particles per momentum mode.
It is equivalent to the equal-time definition \labelcref{eq:distr} in terms of the statistical two-point function introduced in \Cref{sec:clas-stat}.

Depending on the driving frequency, we identify three qualitatively distinct regimes as shown in \Cref{fig:resonantb}, and summarised schematically in \Cref{fig:NTFP-driven}.
We find that the self-similar transport associated with nonthermal fixed points breaks down within a narrow window of driving frequencies close to the parametric resonance of the driven shell, $\omega \approx 2\omega_p$, where $\omega_p$ denotes the frequency of the shell modes $\omega_p = \sqrt{m^2+p^2}$, with $m=1$ and $p=0.4$--$0.6\,Q$.
Far above resonance, e.g.\ for $\omega=8\,Q$ (\Cref{fig:occ-8}), the drive has no significant effect on the infrared, and the system exhibits the inverse particle cascade with the same self-similar scaling as isolated overoccupied systems \cite{PineiroOrioli:2015cpb}.
This scaling behaviour is remarkably robust and persists even at driving amplitudes $A=m^2$.
Below resonance, for $\omega=1.75\,Q$ (\Cref{fig:occ-1p75}), the cascade initially develops in the same way, but the infrared occupation decreases again at late times.
For $\omega=2.2\,Q$ (\Cref{fig:occ-2p2}), the occupation of the infrared modes decreases by more than two orders of magnitude while the occupation at higher momenta grows, before the system settles into a nonthermal stationary state.
We refer to this regime as infrared depletion.
Close to resonance, the drive parametrically amplifies the shell modes and detunes their frequency from that of the neighbouring undriven modes.
Since the drive acts only on the shell, this perturbation reaches the infrared solely through $2\leftrightarrow 2$ scattering, which then removes particles from the infrared instead of transporting them towards it, halting the inverse cascade.
For the slightly larger frequency $\omega=2.4\,Q$ (\Cref{fig:occ-2p4}), the depletion is so rapid that the system appears to reach the nonthermal stationary state directly, and the distribution function remains unchanged over the simulated times, even though energy is continuously injected by the drive.

Our results highlight how periodic driving can either preserve or qualitatively alter the far-from-equilibrium dynamics, depending on its relation to intrinsic timescales in the system. This makes driven quantum field theories a rich testing ground for exploring the boundaries of universal behaviour far from equilibrium.
For a more detailed discussion of these results, we refer to \Cref{sec:StationaryDynamics}.

\section{Classical-statistical lattice simulations}
\label{sec:clas-stat}

We consider a two-component real scalar field $\phi_a(t, \boldsymbol{x})$ with $a = 1, 2$ in two spatial dimensions, subject to a time-periodic parametric drive.
The classical action is given by
\begin{align}\nonumber
    S[\phi] = \int_{t, \boldsymbol{x}} \bigg[ &\, \frac{1}{2} (\partial_\mu \phi_a )^2- \frac{m^2}{2} (\phi_a )^2- \frac{\lambda}{4! 2} (\phi_a \phi_a)^2 \\
    &\, + \frac{A}{2}\sin(\omega t)\, \phi_a \big(\hat P_K \phi_a\big) \bigg],
\end{align}
where $	\int_{t, \boldsymbol{x}} \equiv \int dt \int d^2x$, $m$ is the bare mass, $\lambda$ is the coupling constant, and $A$ and $\omega$ are the driving amplitude and frequency.
The operator $\hat P_K$ projects onto the momentum shell $K = \{\boldsymbol{p} : k_{\mathrm{lo}} \le |\boldsymbol{p}| \le k_{\mathrm{hi}}\}$,
\begin{align}
    \big(\hat P_K \phi\big)(\boldsymbol{x}) = \int_{\boldsymbol{p}} e^{i\boldsymbol{p}\boldsymbol{x}}\, \Theta_K(\boldsymbol{p})\, \phi(\boldsymbol{p}),
    \label{eq:projector}
\end{align}
with $\Theta_K(\boldsymbol{p}) = 1$ for $\boldsymbol{p}\in K$ and $0$ otherwise.
Both field components are driven.
In the weak-coupling limit $\lambda \ll 1$, the quantum dynamics of highly occupied systems can be well approximated by classical-statistical field theory (truncated Wigner approach), at not too late evolution times \cite{Polkovnikov:2009ys}.
Within this classical-statistical framework, the initial conditions for the fields are sampled based on
\begin{align}\nonumber 
   \phi(0, \boldsymbol{p}) =& \sqrt{\frac{f(0, p)}{p}}\, c(\boldsymbol{p})\,, \\[1ex]
 \pi(0, \boldsymbol{p}) = & \sqrt{p\, f(0, p)}\, \tilde{c}(\boldsymbol{p})\,,
\end{align}
where $p = |\boldsymbol{p}|$, and the complex random coefficients $c(\boldsymbol{p})$ and $\tilde{c}(\boldsymbol{p})$ are independently drawn from Gaussian distributions, which also satisfy  
\begin{align}
    \left\langle c(\boldsymbol{p}) \left(c(\boldsymbol{q})\right)^* \right\rangle_{\mathrm{cl}} = V\, \delta_{\boldsymbol{p}, \boldsymbol{q}}\,,
    \label{eq:gaussians}
\end{align}
and similarly for $\tilde{c}(\boldsymbol{p})$.
Observables are computed by taking ensemble averages, where each realisation is evolved in real space according to the classical equations of motion,
\begin{align}\nonumber 
\partial_t \phi_a =&\, \pi_a\,, \\[1ex]
\partial_t \pi_a =&\, \nabla^2 \phi_a - m^2 \phi_a - \frac{\lambda}{12} \phi_a \sum_b \phi_b^2 + A \sin(\omega t)\, \big(\hat P_K \phi_a\big)\,.
\label{eq:eom}
\end{align}
Throughout, we drive the shell $k_{\mathrm{lo}}=0.4\,Q \le |\boldsymbol{p}| \le k_{\mathrm{hi}}=0.6\,Q$.
For the numerical simulations, the fields $\phi(t,\boldsymbol{x})$ and $\pi(t,\boldsymbol{x})$ are discretised on a spatial lattice with spacing $a_s$, volume $V=(N_sa_s)^2$ and time step $a_t=a_s/40$, where we employ a grid with $N_s=1024$, $a_s=Q^{-1}$, renormalised mass $m/Q=1$, evolve up to $t=16000\,Q^{-1}$, and average over $100$ realisations to compute observables.
We have further verified numerically that our results are insensitive to the choice of lattice spacing between $Qa_s = 0.8$ and $Qa_s = 1.2$.
At every time step, the projected field $\hat P_K\phi$ is obtained by a fast Fourier transform, setting all modes outside $K$ to zero, and transforming back.
For more details on the numerical implementation, we refer to \Cref{app:numerics}, and the dependence of our results on the choice of the driven shell is discussed in \Cref{app:driveshell}.

The relevant two-point correlation function we consider is based on the statistical function
\begin{align}\nonumber 
F\left(t, t^{\prime}, \boldsymbol{x}-\boldsymbol{x}^{\prime}\right)= &\, \frac{1}{2 N}\left\langle\phi_a(t, \boldsymbol{x}) \phi_a\left(t^{\prime}, \boldsymbol{x}^{\prime}\right)\right. \\
&\, \left.+\phi_a\left(t^{\prime}, \boldsymbol{x}^{\prime}\right) \phi_a(t, \boldsymbol{x})\right\rangle,
\label{eq:statfn}
\end{align}
which is given as the expectation value of an anticommutator of fields, and can be calculated in the classical-statistical framework as the classical expectation value of the corresponding product of fields.
Based on this, the occupation number distribution $f(t,\pp)$ of bosonic modes can be defined at equal times $t=t'$ \cite{PineiroOrioli:2015cpb} as
\begin{align}
\frac{f(t, \boldsymbol{p})}{\omega(t, \boldsymbol{p})} \equiv \int d^d x e^{-i \boldsymbol{p x}} F(t, t, \boldsymbol{x}),
\end{align}
with the dispersion relation $\omega(t,\pp)$.
For $|\pp|>0$, we may write 
\begin{align}
\frac{f(t, \boldsymbol{p})}{\omega(t, \boldsymbol{p})}=F(t, t, \boldsymbol{p})=\left.\frac{\sqrt{F\left(t, t^{\prime}, \boldsymbol{p}\right) \partial_t \partial_{t^{\prime}} F\left(t, t^{\prime}, \boldsymbol{p}\right)}}{\sqrt{\partial_t \partial_{t^{\prime}} F\left(t, t^{\prime}, \boldsymbol{p}\right) / F\left(t, t^{\prime}, \boldsymbol{p}\right)}}\right|_{t=t^{\prime}},
\end{align}
which allows us to compute the distribution function as
\begin{align}
f(t, \boldsymbol{p})=\left.\sqrt{F\left(t^{\prime}, t, \boldsymbol{p}\right) \partial_{t^{\prime}} \partial_t F\left(t^{\prime}, t, \boldsymbol{p}\right)}\right|_{t^{\prime}=t}.
\label{eq:distr}
\end{align}
Furthermore, the corresponding dispersion relation can also be calculated as
\begin{align}
\omega(t, \boldsymbol{p})=\left.\sqrt{\frac{\partial_t \partial_{t^{\prime}} F\left(t, t^{\prime}, \boldsymbol{p}\right)}{F\left(t, t^{\prime}, \boldsymbol{p}\right)}}\right|_{t=t^{\prime}}.
\label{eq:omega-extract}
\end{align}
We consider initial conditions with high occupation modes
\begin{align}
f(t=0, \boldsymbol{p})=\frac{n_0}{\lambda} \Theta(Q-p)
\label{eq:inicond}
\end{align}
with $n_0=100$ up to a characteristic momentum scale $Q$, which is the physical scale governing the dynamics. 
We use periodic boundary conditions on the lattice, for which the squared momenta are given by the eigenvalues of the lattice Laplacian,
\begin{align}
\boldsymbol{p}^2 \mapsto \sum_{i=1}^d \frac{4}{a_s^2} \sin ^2\left(a_s p_i / 2\right),
\end{align}
where $p_i=\frac{2 \pi n_i}{N_s a_s}, n_i=0, \ldots, N_s-1$. 

All explicit dependence on the coupling constant $\lambda$ disappears once the fields are rescaled as $\phi \rightarrow \lambda^{1/2} \phi$ and $\pi \rightarrow \lambda^{1/2} \pi$.
This reflects the fact that the dynamics become independent of $\lambda$ in the limit $\hbar \to 0$, or equivalently, in the weak-coupling limit $\lambda \to 0$ with $\lambda f$ held fixed.
In the following, figures are shown in appropriate units of $Q$, which remains the only dimensionful parameter in the dynamics.

\section{Relativistic scalar fields far from equilibrium}
\label{sec:driven-sec}

Before turning to the effects of the drive close to resonance, we first establish the baseline against which they are compared.
In this section, we review the kinetic description of overoccupied relativistic scalar fields and the self-similar infrared cascade associated with the nonthermal fixed point in isolated systems.
We then show that this scaling behaviour persists in the driven system away from the resonance window, with the drive leaving the infrared dynamics essentially unaffected.
This sets the stage for \Cref{sec:StationaryDynamics}, where we discuss how the cascade breaks down when the drive frequency approaches the parametric resonance of the driven shell.

\subsection{Kinetic theory approach}
\label{sec:KineticTheory} 

Kinetic theory provides a powerful framework for describing the transport of conserved charges in many-body systems. 
Perturbative kinetic approaches have long been established for weak wave turbulence \cite{nazarenko2011wave, Micha:2004bv} and phenomena such as Bose condensation \cite{Semikoz:1994zp, Semikoz:1995rd}, and more recently, the dynamics in nonperturbative regimes, where large occupancies at low momenta result in strongly nonlinear dynamics, have also been successfully described \cite{Berges:2008sr, Berges:2010ez, Scheppach:2009wu, Rosenhaus:2024iqw, Rosenhaus:2026dpo}.
To complement our classical-statistical lattice simulations, we make use of kinetic theory to study the nonequilibrium dynamics of the driven relativistic $O(2)$ scalar field.
Our focus lies on the infrared regime, where overoccupied initial conditions give rise to nonperturbative behaviour.
For isolated systems, overoccupied initial conditions lead to the attractor solution associated with nonthermal fixed points.
This leads to a characteristic dual cascade which can be well understood in terms of self-similar transport of conserved charges.
This dual cascade can be described by universal scaling functions and exponents and reflects the system’s redistribution of energy and particles in momentum space.
In the infrared regime, this corresponds to conserved particle number, which arises even in a relativistic theory due to the emergence of a mass gap \cite{PineiroOrioli:2015cpb}. 

Even though the system we consider is in a far-from-equilibrium state, the dynamics of the $N$-component scalar fields has been found to be accurately described by quasiparticles and their elastic scatterings \cite{Shen:2019jhl, Boguslavski:2019ecc, Noel:2025mtb}.
In this context, a kinetic description that captures the self-similar evolution of the distribution function can be described by a Boltzmann-type kinetic equation \cite{PineiroOrioli:2015cpb, Chantesana:2018qsb}.
We extend the existing framework by adding a driving force to the equation which tracks the time evolution of the distribution function $f(t,\pp)$, 
\begin{align}
    \partial_tf(t,\boldsymbol{p})=C[f](t,\boldsymbol{p})+D[f](t,\boldsymbol{p}),
    \label{eq:boltzmann-mod}
\end{align}
where $C[f](t,\boldsymbol{p})$ is a generic \textit{collision integral}, which represents the elastic scattering of quasiparticles, and $D[f](t,\boldsymbol{p})$ accounts for the influence of the driving force.

\subsection{Infrared cascade and self-similar dynamics}
\label{sec:IRcascade}
\begin{figure}[!ht]
        \includegraphics[width=0.45\textwidth]{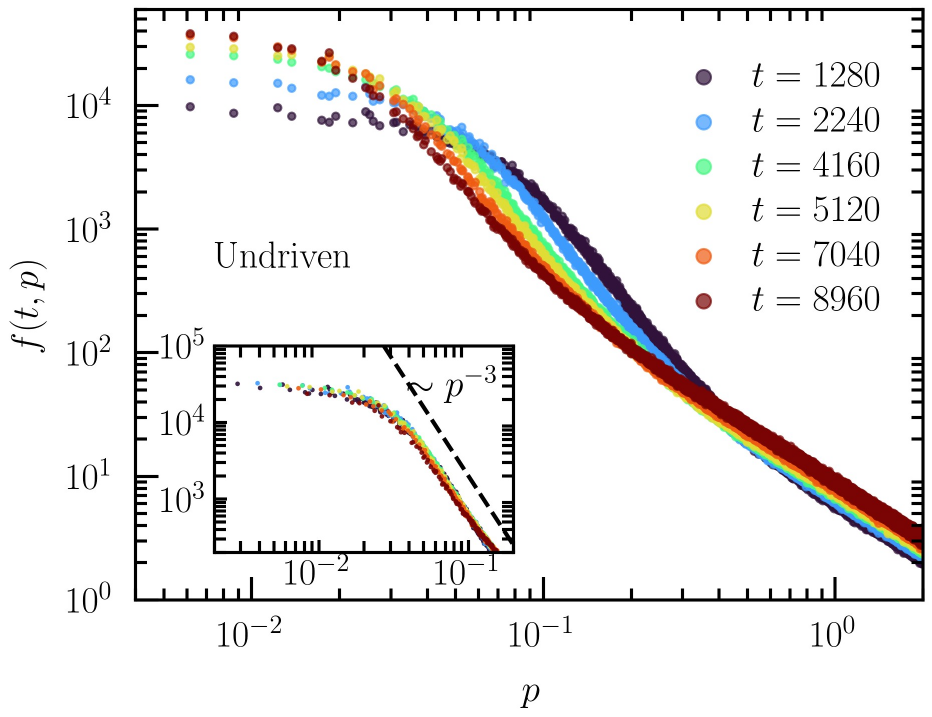}
        \caption{Evolution of the occupation number distribution $f(t,\pp)$ for a two-component relativistic scalar theory in two dimensions for the typical infrared particle cascade scenario in the isolated system, i.e.\ without drive ($A=0$). The inset shows the rescaled curves according to \labelcref{eq:selfsimilar} with scaling exponents $\alpha = 0.85$ and $\beta = 0.55$, extracted as described in \Cref{app:scalingan}, and the power-law exponent $\kappa=2.97 \pm 0.02$. Momenta and times are given in units of $Q$.\hspace*{\fill}}  
        \label{fig:IRcascade}
\end{figure}

In the absence of driving, or when the driving term is subdominant, the dynamics is governed predominantly by the collision integral. 
In this regime, known results for isolated, overoccupied systems apply. 
Specifically, for the infrared region, the occupation numbers become large, $f(t,\boldsymbol{p}) \gg 1$, leading to nonperturbative dynamics where standard perturbative expansions break down.
To consistently capture the dynamics in this regime, we recall the vertex-resummed kinetic equation derived from a $1/N$ expansion at next-to-leading order in the number of field components, which is applicable to our $O(2)$ scalar system.\footnote{The relevant excitation for large-$N$ dynamics has been found in an $O(2)$ system for similar initial conditions to those considered here \cite{Boguslavski:2019ecc}.}

Near the nonthermal fixed point, the infrared cascade evolves self-similarly,
\begin{align}
f(t,\boldsymbol{p}) = t^\alpha f_S(t^\beta |\boldsymbol{p}|),
\label{eq:selfsimilar}
\end{align}
with universal scaling exponents $\alpha$ and $\beta$ and a time-independent scaling function $f_S$.
This self-similarity implies that the distribution evolves by a rescaling of both amplitude and momentum scale:
\begin{align}
f(t,\boldsymbol{p}) = s^{\alpha/\beta} f(s^{-1/\beta} t, s \boldsymbol{p}) \
\Rightarrow f(t,\boldsymbol{p}) = t^\alpha f_S(t^\beta |\boldsymbol{p}|),
\end{align}
where the choice $s^{-1/\beta} t = 1$ yields the form \labelcref{eq:selfsimilar}.

The scaling exponents $\alpha$ and $\beta$ are constrained by conservation laws. 
In the infrared regime, the effective conservation of particle number due to the dynamically generated mass gap leads to:
\begin{align}
n(t) = \int \frac{d^d p}{(2\pi)^d} f(t,\boldsymbol{p}) \sim t^{\alpha - d\beta} \Rightarrow \alpha = d\beta.
\label{eq:particle-cons}
\end{align}

A second constraint comes from the requirement of fixed point invariance of the kinetic equation. 
The collision integral scales as
\begin{align}
C[f](t,\pp) = s^{-\mu}C[f](s^{-1/\beta}t,s \pp),
\end{align}
where the scaling exponent $\mu$ depends on the underlying theory. 
Equating the time scaling on both sides of the kinetic equation \labelcref{eq:boltzmann-mod} (without the driving force) gives the relation
\begin{align}
\alpha - 1 = -\beta \mu.
\label{eq:scalingrelation}
\end{align}
Considering the kinetic equations for $2 \leftrightarrow 2$ scattering processes, the nonperturbative analysis based on vertex-resummed kinetic theory shows that $\beta=0.5$ for the inverse transport process, which has been confirmed by classical-statistical lattice simulations for both relativistic and nonrelativistic theories \cite{PineiroOrioli:2015cpb}.

The scaling function is well described by \cite{PineiroOrioli:2015cpb, Karl:2016wko}
\begin{align}
f(t, p) \approx\left(\frac{\mathcal{N}(t)}{p_{\mathrm{IR}}^2(t)+p^2}\right)^{\kappa / 2},
\label{eq:distribution}
\end{align}
with normalisation $\mathcal{N}(t) \sim t^{2(\alpha / \kappa-\beta)}$, which we also find numerically for the isolated system, as shown in \Cref{fig:IRcascade}.
The momentum scale $p_{\mathrm{IR}}$ separates an infrared plateau from a power-law fall-off $p^{-\kappa}$ at higher momenta.
Deep in the infrared, the distribution either stays flat \cite{Moore:2015adu} or rises with a power much smaller than $\kappa$ \cite{PineiroOrioli:2015cpb}.
Together, \labelcref{eq:selfsimilar,eq:distribution} describe an inverse particle cascade: the infrared occupations grow as $t^{\alpha}$ while $p_{\mathrm{IR}}(t) \sim t^{-\beta}$ moves to lower momenta.
In isolated systems, this cascade leads to Bose condensation.
Classical-statistical simulations of overoccupied scalar theories comparable to ours find $\beta \approx 0.5$ and $\alpha \approx d\beta$, consistent with a universal nonthermal fixed point.

In our setting, the inclusion of a periodic drive in \labelcref{eq:boltzmann-mod} allows us to study deviations from this universal attractor behaviour, and in particular, the transition from scaling to stationary regimes that arise under continuous energy injection.
For driving frequencies away from the resonance window, we find that the infrared cascade remains remarkably robust, even at $A=m^2$, giving rise to a self-similar transport process characterised by $\beta \approx 0.5$.
We show the time evolution of the distribution function for $\omega=8\,Q$ in \Cref{fig:occ-8}, where the drive has no visible effect on the infrared dynamics, and the rescaled distributions collapse onto a single curve according to \labelcref{eq:selfsimilar} (inset).
For $\omega=1.75\,Q$, below the resonance window, the cascade initially develops in the same way, as shown in \Cref{fig:occ-1p75}, but the infrared occupation decreases again at late times.
We find the scaling exponent $\kappa\approx 3$ for the powerlaw fall-off $p^{-\kappa}$ in the distribution function, which is in line with the known $\kappa = d+1$ for the case of (stationary) strong wave turbulence \cite{PineiroOrioli:2015cpb}.

\section{Results: Driven relativistic scalar fields at resonance}
\label{sec:StationaryDynamics} 

\begin{figure*}[!ht]
\centering
\begin{subfigure}{\textwidth}
    \centering
    \includegraphics[width=0.49\linewidth]{time_legend.pdf}
\end{subfigure}
\par\smallskip
\begin{subfigure}[t]{0.294\textwidth}
    \centering
    \adjustbox{trim={0.016\width} {0.04\height} {0.030\width} {0.04\height},clip,width=\linewidth}{\includegraphics{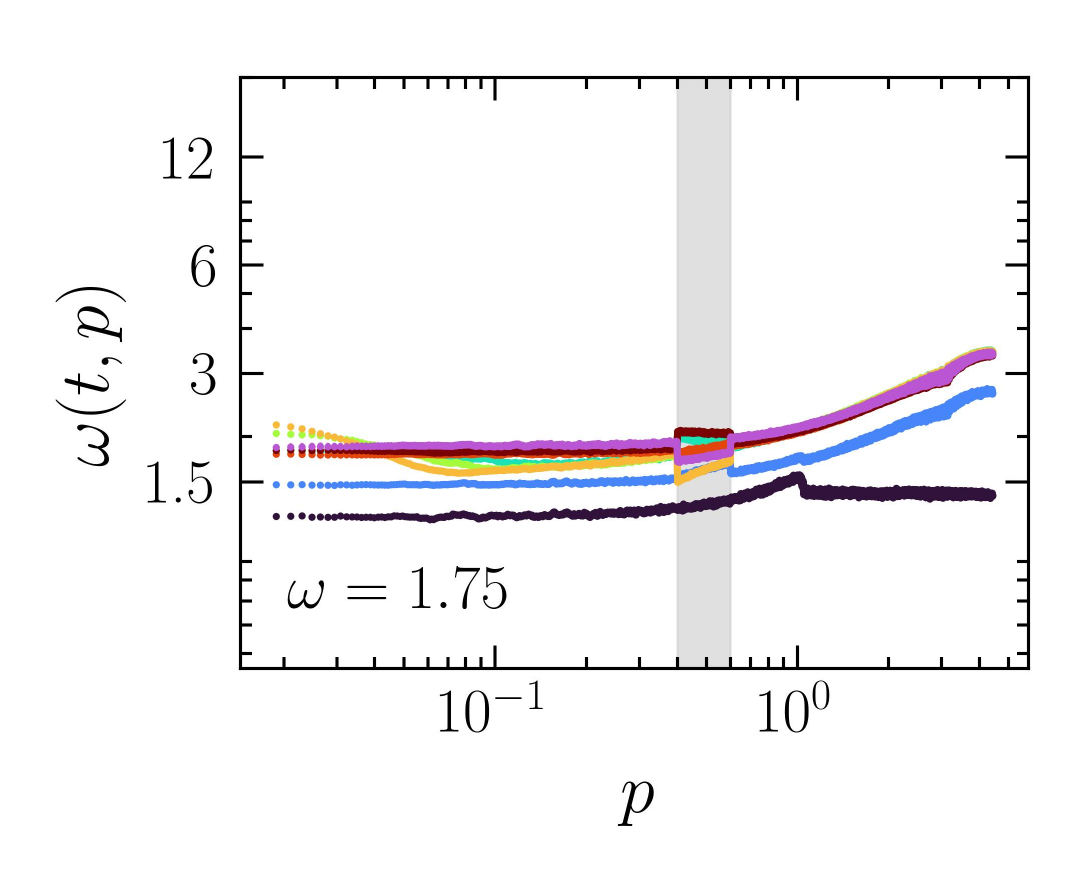}}
    \caption{(Transient) infrared cascade}
    \label{fig:disp-1p75}
\end{subfigure}\hfill
\begin{subfigure}[t]{0.230\textwidth}
    \centering
    \adjustbox{trim={0.222\width} {0.04\height} {0.030\width} {0.04\height},clip,width=\linewidth}{\includegraphics{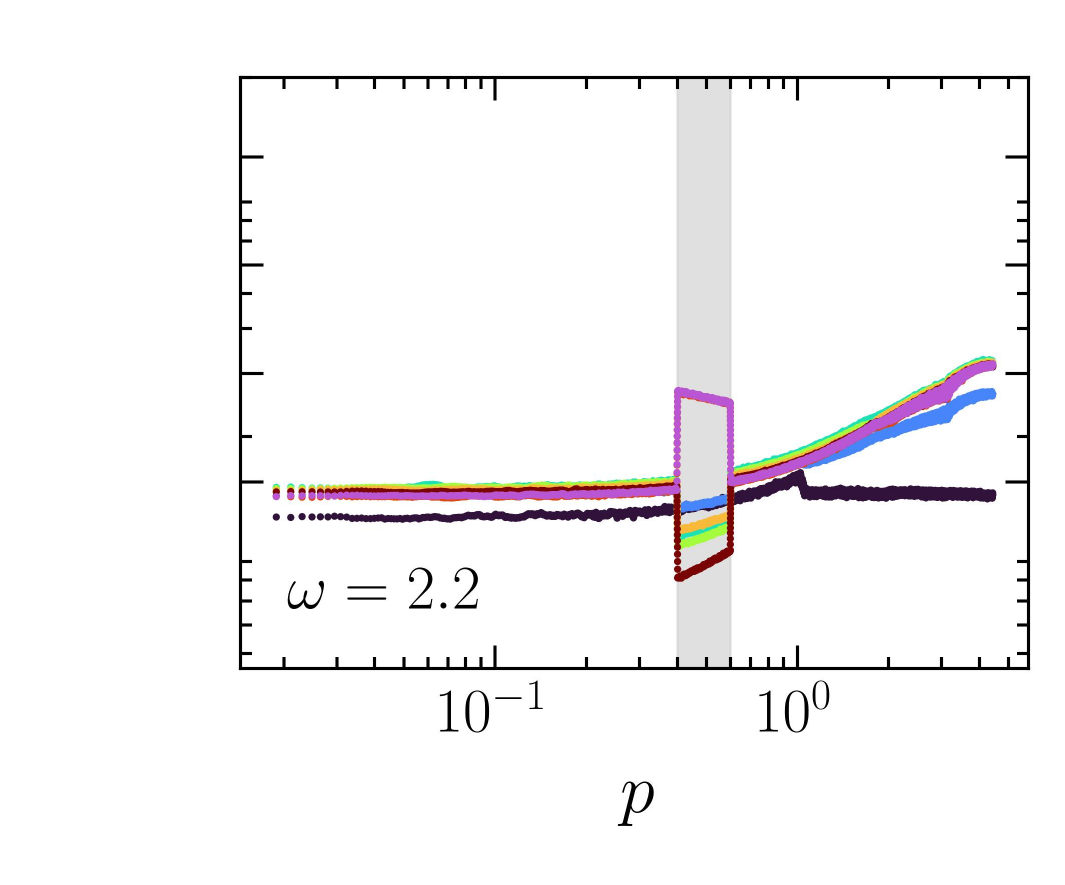}}
    \caption{Infrared depletion}
    \label{fig:disp-2p2}
\end{subfigure}\hfill
\begin{subfigure}[t]{0.230\textwidth}
    \centering
    \adjustbox{trim={0.222\width} {0.04\height} {0.030\width} {0.04\height},clip,width=\linewidth}{\includegraphics{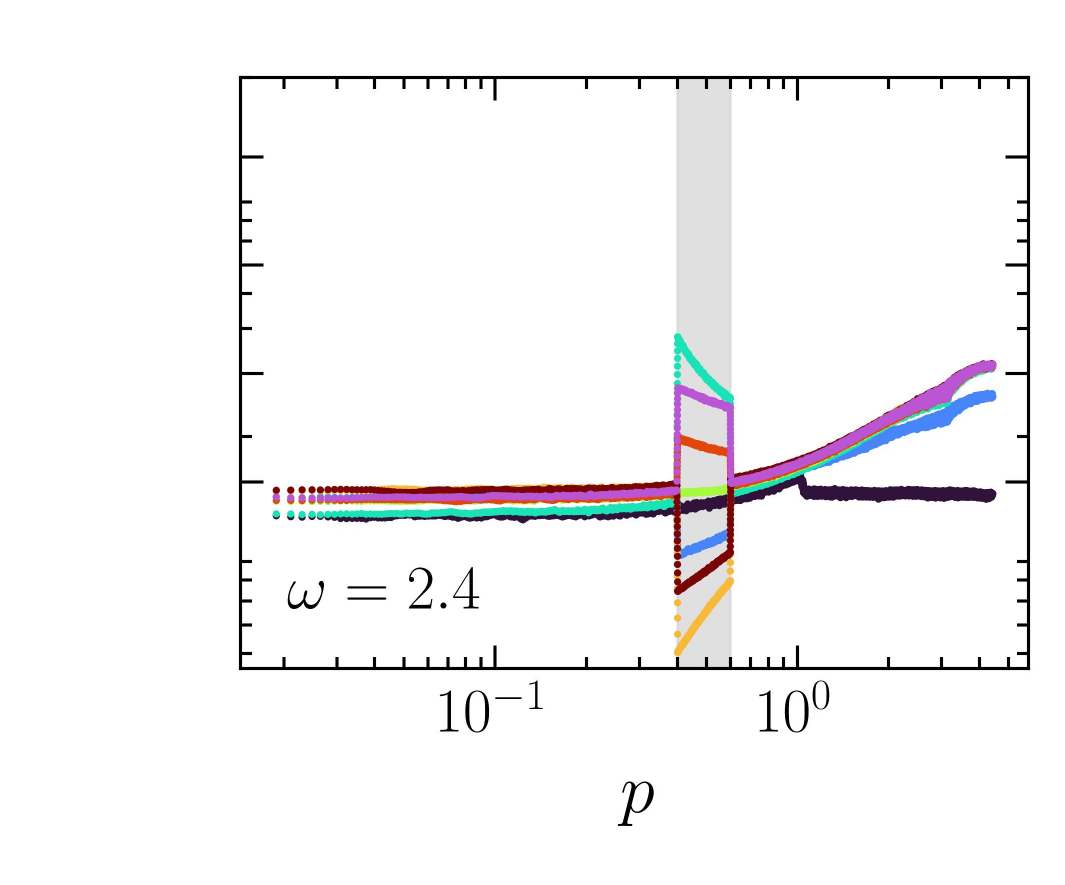}}
    \caption{Stationary state}
    \label{fig:disp-2p4}
\end{subfigure}\hfill
\begin{subfigure}[t]{0.230\textwidth}
    \centering
    \adjustbox{trim={0.222\width} {0.04\height} {0.030\width} {0.04\height},clip,width=\linewidth}{\includegraphics{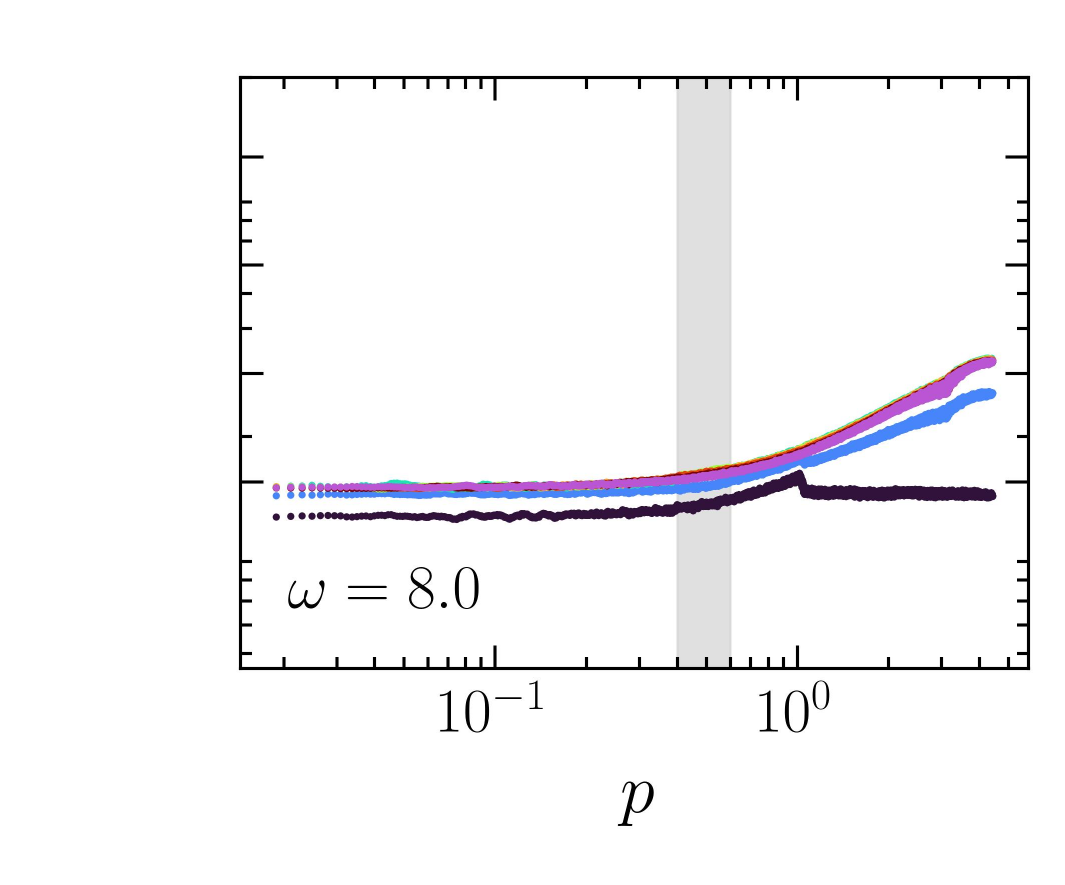}}
    \caption{Infrared cascade}
    \label{fig:disp-8}
\end{subfigure}
\caption{Time evolution of the extracted dispersion relation $\omega(t,p)$ for the four driving frequencies of \Cref{fig:resonantb}, all at $A=m^2$. The grey band marks the driven shell, and colours indicate the time as given in the legend. Momenta, times and frequencies are given in units of $Q$.
        \subref{fig:disp-1p75}: For $\omega = 1.75\,Q$, the infrared frequencies rise over time, and the shell modes show only a weak step relative to the undriven dispersion.
        \subref{fig:disp-2p2}: In the infrared depletion regime ($\omega = 2.2\,Q$), the dispersion of the undriven modes remains nearly unchanged, whereas inside the driven shell the extracted frequency departs strongly from the undriven dispersion and varies in time.
        \subref{fig:disp-2p4}: In the stationary regime ($\omega = 2.4\,Q$), the dispersion of the undriven modes is approximately constant, while inside the shell the extracted frequency again departs strongly from the undriven dispersion and varies in time.
        \subref{fig:disp-8}: In the inverse cascade regime ($\omega = 8\,Q$), the dispersion remains close to the relativistic form throughout, with no visible effect of the drive on the shell modes.\hspace*{\fill}}
        \label{fig:dispersions}
\end{figure*}

In this section, we present our findings on how driving influences relativistic $O(2)$ scalar fields starting from overoccupied initial states.
We fix the driving amplitude to $A=m^2$ and the driven shell to $0.4\,Q\le|\boldsymbol{p}|\le 0.6\,Q$, and vary the driving frequency $\omega$.
We note that for a single component scalar field $N=1$, we were unable to find stable scaling dynamics in the presence of the drive.
This behaviour can be understood in terms of the stability of the resulting quasicondensate in relativistic scalar field theories. 
In the $O(1)$ case, the quasicondensate forming in the zero-momentum mode is significantly more unstable than for $N > 1$, with its decay products accumulating at a single momentum mode in the UV \cite{Moore:2015adu}.
We have found that driving such a system leads to divergences of the occupation number distribution due to this mode. 
However, for $N=2$, we observe nontrivial dynamics at specific frequencies, as follows. 

\subsection{Infrared depletion and stationary dynamics}
\label{sec:resonance}
For a parametric drive, the natural frequency scale is set by the driven modes themselves; a mode with frequency $\omega_p$ is parametrically amplified when the drive frequency is close to $2\omega_p$.
For the shell $0.4\,Q\le p\le 0.6\,Q$, the bare dispersion gives $2\sqrt{m^2+p^2}\approx 2.2$--$2.3\,Q$.
As seen in \Cref{fig:resonantb}, we find that the infrared cascade breaks down in a narrow window of driving frequencies around $\omega\approx 2.2$--$2.4\,Q$, close to this estimate.\footnote{Since interactions shift the effective mass of the quasiparticles, this estimate is only approximate.
A systematic determination of the position and width of this window is left to future work.}
Below the resonance window, for $\omega=1.75\,Q$ (\Cref{fig:occ-1p75}), the inverse cascade initially develops as in the isolated system, but the infrared occupation decreases again at late times, $t\gtrsim 5000\,Q^{-1}$.

For $\omega=2.2\,Q$ (\Cref{fig:occ-2p2}) we observe infrared depletion, where the occupation of the infrared modes decreases by more than two orders of magnitude over time, to $f\sim 20$, while the plateau extends to larger momenta, up to the lower edge of the driven shell.
At the same time, the occupation at high momenta $p\gtrsim Q$ increases.
The boundaries of the driven shell at $p=0.4\,Q$ and $0.6\,Q$ are visible as kinks in the distribution, with an enhanced occupation of the shell modes at intermediate times.
Since the drive enters the equations of motion as a periodically modulated, momentum-dependent mass for the modes inside the shell $K$, the dispersion relation of these modes becomes time-dependent,
\begin{align}
    \omega^2(t,p) = p^2 + m^2 - A \sin(\omega t)\,\Theta_K(p)\,,
    \label{eq:dispersion}
\end{align}
while modes outside $K$ retain the undriven dispersion $\omega^2 = p^2 + m^2$, as shown in \Cref{fig:dispersions}.
Within the resonance window, the drive strongly excites the shell modes and shifts their frequencies away from those of the neighbouring undriven modes.
In the infrared depletion regime, the frequency extracted inside the shell departs strongly from that of the neighbouring undriven modes, $\approx 1.4\,Q$, and varies between $\approx 1\,Q$ and $\approx 2.6\,Q$ over time (\Cref{fig:disp-2p2}).
As a consequence, $2 \leftrightarrow 2$ scattering processes involving shell modes no longer satisfy the energy conservation of the undriven system.
Importantly, the drive acts only on the shell, so any change of the occupation below the driven shell must be mediated by interactions.
The infrared depletion seen in \Cref{fig:occ-2p2} thus reflects that scattering with the strongly excited shell modes removes particles from the infrared, instead of feeding it via the inverse cascade.
This depletion is transient, as at later times the infrared occupation stops decreasing, and the system settles into a nonthermal stationary state.

\begin{figure}[!ht]
\includegraphics[width=0.47\textwidth]{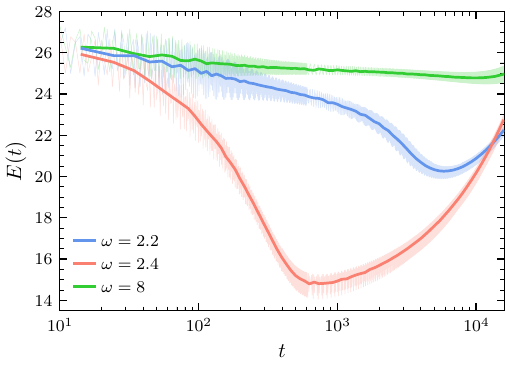}
        \caption{Time evolution of the total energy for $\omega = 2.2$, $2.4$ and $8\,Q$, all at $A=m^2$.
        Faint lines show the raw data, which oscillate at the driving frequency, and solid lines show averages over windows of width $t=160$.
        For $\omega = 8\,Q$ (green), the energy decreases only slowly, by about $5\%$ over the full simulation time.
        For $\omega = 2.2\,Q$ (blue), the energy decreases until $t\approx 6000\,Q^{-1}$ and then grows.
        For $\omega = 2.4\,Q$ (red), the energy drops by almost a half within $t\approx 700\,Q^{-1}$ and subsequently grows. All quantities are given in appropriate units of $Q$.\hspace*{\fill}}
        \label{fig:energyplot}
\end{figure}

At the slightly higher frequency $\omega=2.4\,Q$, the system reaches the nonthermal stationary state directly, and the occupation distribution remains unchanged over the time range shown in \Cref{fig:occ-2p4}.
The boundaries of the driven shell are again visible, here as a step-like enhancement of the occupation inside the shell.
At the same time, the total energy keeps increasing (\Cref{fig:energyplot}), such that the injected energy is not deposited in the infrared modes.
Whether this state persists at later times, given the continued energy injection, remains an open question.

In the kinetic description \labelcref{eq:boltzmann-mod}, the drive term is restricted to the shell, $D[f](t,\boldsymbol{p}) = \Theta_K(\boldsymbol{p})\, D_K[f](t,\boldsymbol{p})$, such that outside the shell
\begin{align}
\partial_t f(t, \boldsymbol{p}) = C[f](t,\boldsymbol{p}), \qquad \boldsymbol{p}\notin K\,.
\label{eq:kineticdriven}
\end{align}
The drive therefore affects the infrared only indirectly, through the occupations and the dispersion of the shell modes which enter the collision integral.
The latter contains energy-conserving delta-functions like $\delta(\omega_p+\omega_l-\omega_q-\omega_r)$, where the four momentum labels refer to the corresponding terms in a $2 \leftrightarrow 2$ scattering process, so that the detuning of the shell modes changes which processes are kinematically allowed.
The infrared depletion corresponds to $C[f]$ becoming net negative at momenta below the driven shell.
We also observe that the distributions in this regime cannot be collapsed onto a universal curve by the rescaling \labelcref{eq:selfsimilar}.
Developing an explicit model for $D_K[f]$ and its effect on the collision integral is left for future work.

\subsection{Dispersion relation}
\label{sec:Dispersion}

\begin{figure*}[!ht]
\centering
        \includegraphics[width=0.82\textwidth]{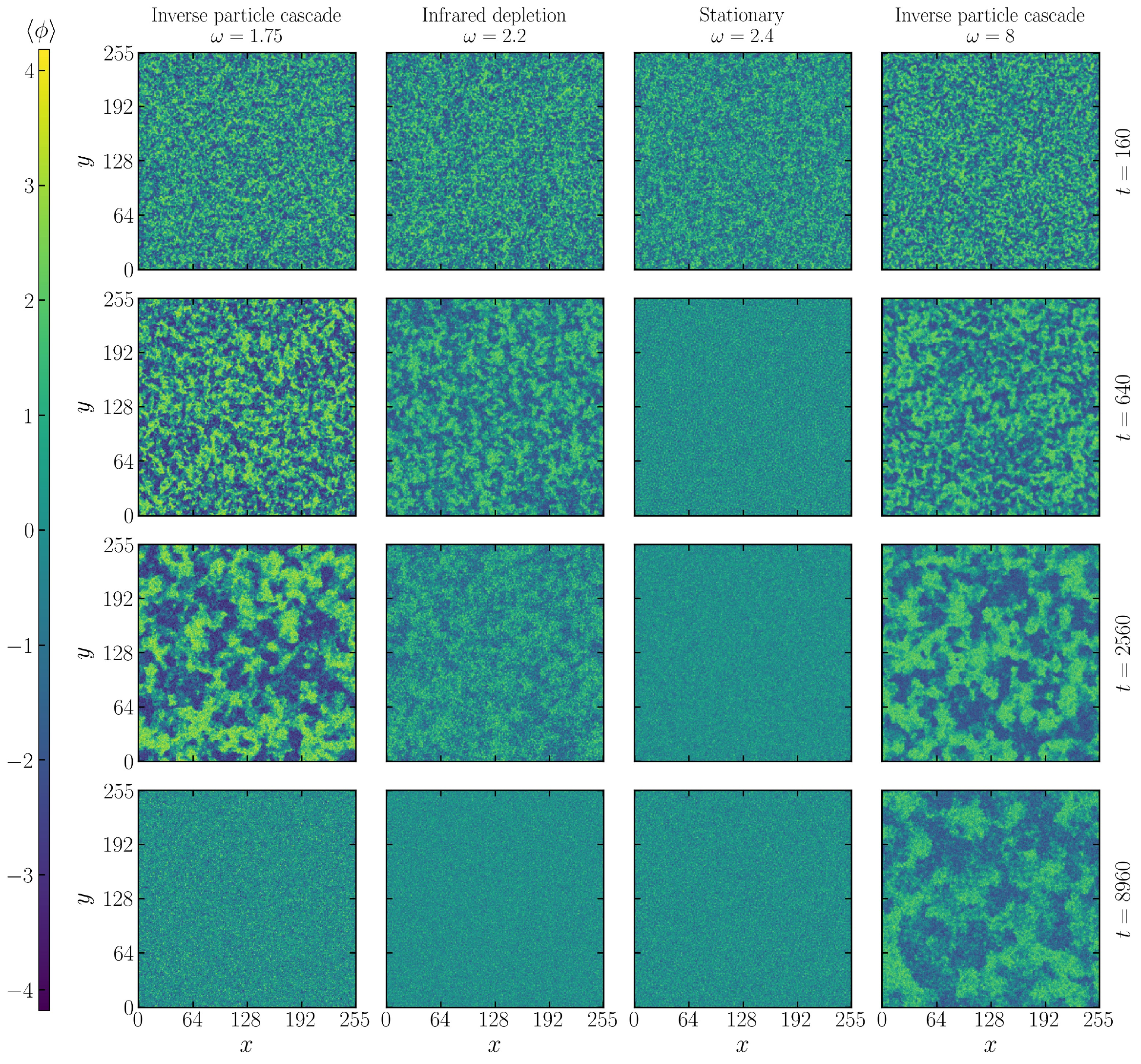}
        \caption{Real-space snapshots of the field $\langle\phi\rangle$, averaged over the two field components, on a $256\times256$ section of the lattice, for the four driving frequencies of \Cref{fig:resonantb} (columns) at times $t = 160$, $640$, $2560$ and $8960\,Q^{-1}$ (rows).
        For $\omega = 8\,Q$, large-scale structures form and coarsen over time, accompanying the self-similar inverse particle transport.
        For $\omega = 1.75\,Q$, structures initially coarsen in the same way, but disappear at late times, when the infrared is depleted.
        Within the resonance window, structures form only transiently for $\omega = 2.2\,Q$ and not at all for $\omega = 2.4\,Q$, and the configurations become spatially homogeneous. Lattice coordinates are given in units of the lattice spacing $a_s = Q^{-1}$, and times in units of $Q^{-1}$.\hspace*{\fill}}
        \label{fig:scaleinvariancebest}
\end{figure*}
Further evidence supporting our interpretation comes from an analysis of the dispersion relations extracted from the simulations, computed according to \labelcref{eq:omega-extract} and shown in \Cref{fig:dispersions}.
In the inverse cascade regime at $\omega = 8\,Q$ (\Cref{fig:disp-8}), the dispersion is well described by the standard relativistic form $\omega(t,p)=\sqrt{m^2+\boldsymbol{p}^2}$. Here, the time-averaged effective mass is $m_{\mathrm{eff}}=1.454\pm0.035$, which shows only a very slow decrease with time. 
The slow evolution of the mass reflects the fact that the redistribution of energy is constrained by the approximate particle-number conservation law.
Such a finding is also comparable with previous works which studied nonthermal fixed points in relativistic scalar systems \cite{PineiroOrioli:2015cpb, PineiroOrioli:2018hst}.
For $\omega=1.75\,Q$ (\Cref{fig:disp-1p75}), in contrast, the frequencies of the undriven infrared modes increase noticeably over time, while the driven shell shows only a weak step.

In the infrared depletion regime (\Cref{fig:disp-2p2}), the dispersion of the undriven modes remains close to that of the inverse cascade regime, with only small variations in time.
The pronounced changes are confined to the driven shell, where the extracted frequency departs strongly from the undriven dispersion and changes with time.
The drive thus does not appreciably alter the quasiparticle properties of the undriven modes, but strongly detunes the shell modes.
Scattering processes involving the shell are then no longer resonant with respect to the undriven dispersion, which changes the balance of the collision integral in the infrared, as discussed in \Cref{sec:resonance}.
In the stationary regime (\Cref{fig:disp-2p4}), the dispersion of the undriven modes remains approximately constant in time.
Inside the shell, the extracted frequency again departs strongly from the undriven dispersion.

\subsection{Energy flow}
\Cref{fig:energyplot} shows the evolution of the total energy $E(t)$ for the three driving regimes discussed above. The energy density is computed on the lattice at each point in space according to
\begin{align}
E(t,\boldsymbol{x})={}&
\frac{1}{2}\pi_a^2
+\frac{1}{2}\left(\nabla\phi_a\right)^2
+\frac{m^2}{2}\phi_a\phi_a
+\frac{\lambda}{4!N}\left(\phi_a\phi_a\right)^2
\nonumber\\
&-\frac{A}{2}\sin(\omega t)\,
\phi_a(t,\boldsymbol{x})
\bigl[\hat P_K\phi_a\bigr](t,\boldsymbol{x})\,,
\label{eq:energy}
\end{align}
and then spatially averaged.
Since $E$ is the expectation value of the time-dependent Hamiltonian, it changes only through the explicit time dependence of the drive,
\begin{align}
  \partial_t E(t) = -\frac{A\omega}{2}\cos(\omega t)\, S_K(t)\,, \quad
  S_K(t) = \big\langle \overline{\phi_a \hat{P}_K\phi_a} \big\rangle\,,
  \label{eq:power}
\end{align}
where the bar denotes the spatial average.
In the absence of driving, $A=0$, we have verified that $E$ is conserved over the full simulation time, such that any change of $E$ reflects energy exchanged with the drive.
The energy oscillates at the driving frequency, as expected from the last term in \labelcref{eq:energy}, while its period-averaged evolution is determined by the correlation between $S_K(t)$ and $\cos(\omega t)$ in \labelcref{eq:power}.

In all three cases, the energy initially decreases, i.e.\ the system transfers energy to the drive.
For $\omega = 8\,Q$, this decrease is weak, about $5\%$ over the full simulation time, and the dynamics closely resembles that of an isolated system.
Within the resonance window, the energy transfer to the drive is much stronger.
For $\omega = 2.2\,Q$, the energy decreases until $t \approx 6000\,Q^{-1}$, which coincides with the end of the infrared depletion in \Cref{fig:occ-2p2}, and only then grows.
For $\omega = 2.4\,Q$, the energy drops by almost a half within $t \approx 700\,Q^{-1}$ and subsequently grows.
In both cases, the minimum of the energy thus marks the end of the infrared depletion, which is gradual for $\omega = 2.2\,Q$ and rapid for $\omega = 2.4\,Q$.

We interpret this behaviour qualitatively within the kinetic picture of \Cref{sec:KineticTheory}.
As long as the infrared is overoccupied, scattering transports particles and energy from the infrared into the strongly excited shell modes, which pass this energy on to the drive, such that $E$ decreases.
Once the infrared has been depleted, this source is exhausted, the shell modes absorb energy from the drive, and the system heats up.
In this sense, what appears as a stationary regime for $\omega = 2.4\,Q$ is one in which the initial overoccupation has been depleted very quickly.

\subsection{Field configurations}
It is also worth looking at real-space snapshots of the field, shown in \Cref{fig:scaleinvariancebest}.
For $\omega = 8\,Q$, where the effect of the drive is negligible, the inverse particle transport is accompanied by a coarsening process, in which large-scale structures form and grow over time.
Such coarsening dynamics has been connected to nonthermal fixed points before \cite{Nowak:2010tm, Karl:2013kua}.
For $\omega = 1.75\,Q$, structures initially coarsen in the same way, but disappear at late times, consistent with the late-time depletion of the infrared in \Cref{fig:occ-1p75}.
Within the resonance window, structures form only transiently for $\omega = 2.2\,Q$ and are absent for $\omega = 2.4\,Q$, such that the late-time configurations show no large-scale structure or long-range coherence, and the fluctuations appear statistically homogeneous and isotropic.
Snapshots of the energy density look similar (not shown).
In all cases, the disappearance of structures follows the depletion of the infrared modes, consistent with the absence of a growing quasicondensate.

\section{Conclusion}
\label{sec:concl}

In this work, we discussed the emergence of nonthermal scaling behaviour in a periodically driven $O(2)$ relativistic scalar field theory with initially overoccupied infrared modes. 
We have scanned the frequency of a parametric drive acting on a shell of momentum modes and observed nontrivial behaviour within a narrow frequency window.

We found that the scaling behaviour associated with nonthermal fixed points is very robust to external driving.
However, when the drive frequency is close to the parametric resonance of the driven modes, the drive strongly excites and detunes these modes (\Cref{fig:dispersions}), and disrupts the scattering processes that sustain the inverse particle cascade.
Depending on the driving frequency, we observe three distinct dynamical regimes, summarised in \Cref{fig:NTFP-driven,fig:resonantb}.
First, away from the resonance window, an inverse particle cascade is observed, which is associated with nonthermal fixed point dynamics, where self-similar scaling is observed in connection with the transport of particle number (\Cref{sec:IRcascade}, \Cref{fig:occ-8}).
In this case, interactions due to the elastic scattering of quasiparticles dominate the dynamics and the driving force can be neglected.
Below the resonance window, the cascade initially develops in the same way, but the infrared is depleted at late times (\Cref{fig:occ-1p75}).
Second, within the window, we observe an infrared depletion, in which scattering with the excited shell modes removes particles from the infrared and hinders further condensate formation (\Cref{fig:occ-2p2}).
Third, at a slightly higher frequency, we observe a stationary regime in which the infrared occupation distribution remains unchanged while the total energy continues to grow (\Cref{fig:occ-2p4,fig:energyplot}).
In the infrared depletion and stationary regimes, the real-space snapshots of the fields $\phi$ show no large-scale structures (\Cref{fig:scaleinvariancebest}).
The underlying coarsening process, responsible for the growth of structures that has been found in the context of the self-similar transport, is no longer observed.
Instead, we see fluctuations that are statistically homogeneous and isotropic.
Moreover, we note that contrary to the attractive nature of nonthermal fixed points that are approached for a wide range of initial conditions, the infrared depletion and stationary states can only be reached for specific external driving parameters. 

Our results open up new avenues in the exploration of potential universal phenomena far from equilibrium in driven systems, and many aspects remain open for investigation.
A natural next step is to study a broader range of initial conditions, including systems with different spatial dimensions and scalar field theories with $N=1$ or larger $N$. 
The inclusion of dissipative forces would make it possible to investigate their interplay with the drive in a driven-dissipative scenario, which would also make it possible to use higher driving amplitudes without overheating the system. 
It would also be worthwhile to develop analytic models of the resonance window, for example by incorporating the parametric excitation of the shell modes into the collision integral, and to map out its dependence on the driving amplitude and the position of the driven shell.

Altogether, these results deepen our understanding of driven nonequilibrium field theories and point toward new opportunities for identifying universal scaling behaviour in far-from-equilibrium settings.

%
\begin{acknowledgments}
We thank M.~Bauer, J.~Berges and T.~Gasenzer for discussions on the topics described here. 
This work is funded by the Deutsche Forschungsgemeinschaft (DFG, German Research Foundation) under Germany’s Excellence Strategy EXC 2181/1 - 390900948 (the Heidelberg STRUCTURES Excellence Cluster) and the Collaborative Research Centre SFB 1225 (ISOQUANT). It is also supported by EMMI and by the GSI Helmholtzzentrum f\"ur Schwerionenforschung and by HGS-HIRe for FAIR. 
VdJ acknowledges financial support from the Deutsche Forschungsgemeinschaft (DFG, German Research Foundation) under project number 550503820.
FRS is supported by the Deutsche Forschungsgemeinschaft (DFG, German Research Foundation) through the Emmy Noether Programme Project No.\ 545261797. 
VN acknowledges support by the ERC grant OPEN-2QS (Grant No. 101164443).
The authors acknowledge support by the state of Baden-Württemberg through bwHPC (bwUniCluster 2.0 and 3.0).
\end{acknowledgments}
%

\appendix
\begingroup
\allowdisplaybreaks

\section{Details on numerical implementation}
\label{app:numerics}

Here, we provide more details about the numerical simulation. 
At the initial time $t_0$ the field $\phi\left(t_0, \boldsymbol{x}\right)$ and its conjugate momentum $\pi\left(t_0, \boldsymbol{x}\right)=\dot{\phi}\left(t_0, \boldsymbol{x}\right)$ are defined as the Fourier transform of the initial condition with added Gaussian noise
\begin{align}
\phi\left(t_0, \boldsymbol{x}\right)=\phi_0+\int \frac{d^d p}{(2 \pi)^d} \sqrt{\frac{f_{\boldsymbol{p}}\left(t_0\right)+1 / 2}{\omega_{\boldsymbol{p}}\left(t_0\right)}} c_{\boldsymbol{p}} e^{i \boldsymbol{p x}},
\end{align}
\begin{align}
\pi\left(t_0, \boldsymbol{x}\right)=\dot{\phi}_0+\int \frac{d^d p}{(2 \pi)^d} \sqrt{\left(f_{\boldsymbol{p}}\left(t_0\right)+1 / 2\right) \omega_{\boldsymbol{p}}\left(t_0\right)}\, \tilde{c}_{\boldsymbol{p}} e^{i \boldsymbol{p} \boldsymbol{x}},
\end{align}
with the initial occupation distribution $f_{\boldsymbol{p}}\left(t_0\right)$, initial dispersion relation $\omega_{\boldsymbol{p}}\left(t_0\right)$, and Gaussian random numbers $c_{\boldsymbol{p}}, \tilde{c}_{\boldsymbol{p}}$, which satisfy \labelcref{eq:gaussians}.
Since the initial state is strongly overoccupied, $f_{\boldsymbol{p}}(t_0)\gg 1$, the quantum half is negligible and we drop it in our simulations.
Moreover, we start without a background field, $\phi_0=\dot{\phi}_0=0$.
These random numbers are computed by 
\begin{align}
c_{\boldsymbol{p}}=A(\boldsymbol{p})\, e^{2 \pi i \alpha(\boldsymbol{p})},
\end{align}
with a Gaussian distributed amplitude $A(\boldsymbol{p})$ and uniformly distributed phase $\alpha \in[0,1]$.
To get a real-valued field $\phi\left(t_0, \boldsymbol{x}\right)$, the coefficients must also satisfy $c_{-\boldsymbol{p}}^*=c_{\boldsymbol{p}}$. 

We solve the time evolution of the fields with a standard leap-frog algorithm in position space, 
\begin{align}
\pi_a(t+a_t)=\pi_a(t)+a_t\,\partial_t \pi_a(t),
\end{align}
\begin{align}
\phi_a(t+a_t)=\phi_a(t)+a_t\,\pi_a(t+a_t),
\end{align}
where $\partial_t \pi_a(t)$ is given by \labelcref{eq:eom} evaluated with the fields $\phi_a(t)$. 
The momenta are thus updated first, and the fields are then updated with the new momenta, which is equivalent to the leap-frog scheme with the momenta defined at half-integer time steps.
Since the initial condition is defined in momentum space, and the correlation functions are also obtained in momentum space while the equations are evolved in real space, in-between we compute discrete (inverse) Fourier transforms. 

To compute observables, we first take ensemble averages. 
We calculate the sum of the squares of the field components in momentum space, $\phi^2(\boldsymbol{p}) = \sum_{a=1}^N |\phi_a(\boldsymbol{p})|^2$, and take the radial average due to isotropy in momentum space. 
The number of available points for the field components increases from low to high momenta. 
Since our main interest lies in the infrared dynamics, we optimise computation time by binning the low-momentum regime separately from the rest of the spectrum. 
We group \( \phi^2(\boldsymbol{p}) \) by momentum into a single bin and compute its arithmetic average with which we compute the statistical function \labelcref{eq:statfn}.

\begin{figure*}[t!]
	\centering
	\includegraphics[width=\textwidth]
	{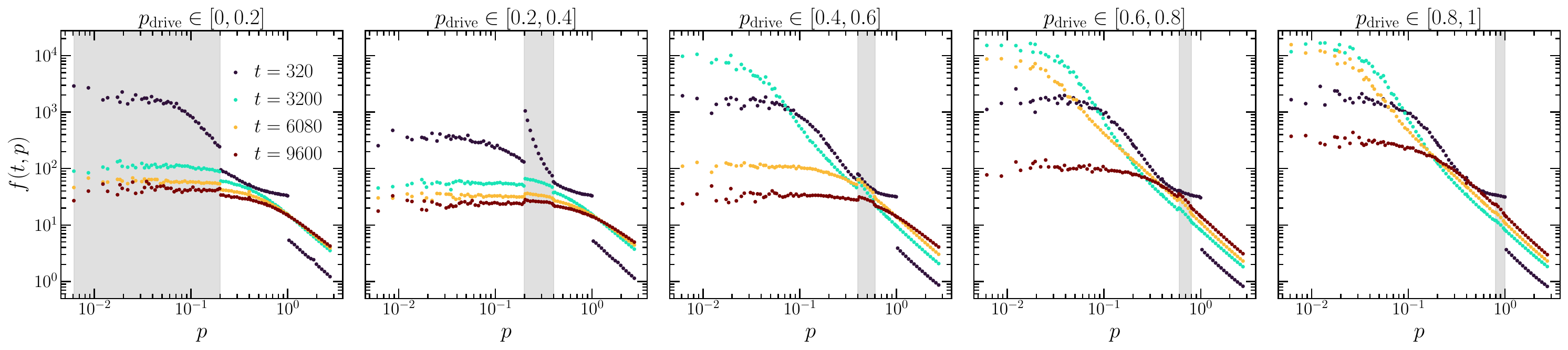}
	\caption{
		Occupation distributions $f(t,p)$ for five drive momentum
		shells at $A=m^2$ and $\omega=2.0\,Q$.
		Grey shading indicates the driven interval in each panel.
		Colours distinguish the times listed in the leftmost panel.
		Curves use averages over consecutive groups of three
		saved snapshots; the legend reports the mean time
		of each group. Momenta, times and frequencies are given in units of $Q$.\hspace*{\fill}
	}
	\label{fig:driveshell}
\end{figure*}

\subsection{Laplacian on a lattice}
\label{app:LatticeLaplacian}

The Laplacian in the equation of motion needs to be discretised on a lattice, which we define by using a second-order accurate nearest-neighbour symmetric approximation. 
The continuous $n$ dimensional Laplacian is defined as 
\begin{align}
    \nabla^2 f= \sum_{i=1}^n\frac{\partial^2 f}{\partial x_i^2},
\end{align}
with an infinitesimal $dx$ that will become $a_s$. 
A numerical way to compute the derivative is by centred differencing. 
The first derivative is defined as
\begin{align}
    f'(x) \approx \frac{f(x+dx)-f(x-dx)}{2dx},
\end{align}
the second derivative as
\begin{align}
    f''(x) \approx \frac{f(x+dx)+f(x-dx)-2f(x)}{dx^2},
\end{align}
which leads to a numerical Laplacian
\begin{align}
    \nabla^2 f\approx \frac{1}{dx^2} \sum_{i=1}^n \big[ f(x+dx\,\hat e_i)+f(x-dx\,\hat e_i)-2f(x)\big],
\end{align}
with the unit vector $\hat e_i$ in the $i$-th direction.
We now define a $d=2$ dimensional lattice with discrete points $(x_i, y_j)$. 
We choose a regular, rectangular lattice with uniform spacing $a_s$ in both spatial directions.
The Laplacian of a function defined on the lattice, $f(x,y) = f(x_i, y_j)$, can be computed as
\begin{align}\nonumber 
\nabla^2 f(x_i, y_j) =&\,  \frac{1}{a_s^2} [ f(x_{i+1}, y_j) + f(x_{i-1}, y_j) 
  + f(x_i, y_{j+1}) 
  \\[1ex] 
  & + f(x_i, y_{j-1}) \
 - 4f(x_i, y_j)]\,.
\label{eq:2dlaplacian}
\end{align}
This expression uses the four nearest neighbours in 2D to approximate the Laplacian at a given lattice site.

\subsection{Discrete Fourier transform}
\label{subsec:discretefourier}

In our simulations, we perform discrete Fourier transforms using a C subroutine library for computing the discrete Fourier transform (FFTW)~\cite{Frigo:2005fftw}. 
The discrete Fourier transform (DFT) in one dimension is defined as
\begin{align}\nonumber 
        \tilde{\phi}(n)&=a_s\sum_{m=0}^{N_s-1}\phi(m)e^{-2\pi i \frac{nm}{N_s}
        }\\[1ex]
        \phi(m)&=\frac{1}{N_sa_s}\sum_{n=0}^{N_s-1}\tilde{\phi}(n)e^{2\pi i \frac{nm}{N_s}},
    \label{eq:discretefourier}
\end{align}
with lattice spacing $a_s$, lattice length $N_s$, as well as the field in position space $\phi(m)$ and momentum space $\tilde{\phi}(n)$. 
Applying the DFT in one dimension to each further dimension gives the multidimensional DFT. 
The normalisation then becomes $a_s^d$ and $1/(N_sa_s)^d$ for $\tilde{\phi}(n_1,n_2,...,n_d)$ and $\phi(m_1,m_2,...,m_d)$ in $d$ dimensions. 
The element $(i,j)$ in momentum space corresponds to the momentum
\begin{align}
\boldsymbol{p} = \frac{2\pi}{N_s a_s} (i, j).
\end{align}
In position space, the element $(i,j)$ corresponds to the spatial coordinate
\begin{align}
\boldsymbol{x} = a_s (i, j).
\end{align}
%


\section{Effect of changing the drive momentum shell}
\label{app:driveshell}

To test how our results depend on the choice of the driven shell, we compare five shells, $[0,0.2]\,Q$, $[0.2,0.4]\,Q$, $[0.4,0.6]\,Q$, $[0.6,0.8]\,Q$, and $[0.8,1.0]\,Q$, at fixed drive amplitude $A=m^2$ and frequency $\omega=2.0\,Q$, averaging over $50$ realisations for each shell.
\Cref{fig:driveshell} shows the corresponding occupation distributions, with the driven interval marked by grey shading in each panel.
For all five shells, the system eventually undergoes infrared depletion: the infrared occupation drops from $f\sim 10^3$--$10^4$ to a plateau at $f\sim 30$--$100$, which extends up to momenta of order $Q$.
The choice of the shell mainly affects when this happens.
The lower the momenta of the driven shell, the earlier the depletion sets in.
For the two lowest shells, the infrared is already depleted at $t=3200\,Q^{-1}$, and no inverse cascade develops.
For the shell $[0.4,0.6]\,Q$ used in the main text, the inverse cascade initially proceeds and the infrared occupation still grows up to $t\approx 3200\,Q^{-1}$, before it is depleted at later times.
For the two highest shells, the depletion is further delayed, and for $[0.8,1.0]\,Q$ it is only partially complete at $t=9600\,Q^{-1}$.
Changing the driven shell therefore advances or delays the onset of the infrared depletion, but does not change the qualitative behaviour of this regime.

\section{Extraction of scaling exponents in the self-similar scaling regime}
\label{app:scalingan}

For our self-similar scaling analysis, we use the $\chi^2$ approach from Ref.~\cite{Berges:2014bba}.
For each pair of exponents $(\alpha,\beta)$ we rescale the distribution function at several time steps with respect to the reference distribution according to
\begin{align}
f_{\mathrm{resc}}(t, \bar{p})=\left(t / t_{\mathrm{ref}}\right)^{-\alpha} f\left(t,\left(t / t_{\mathrm{ref}}\right)^{-\beta} \bar{p}\right),
\end{align}
where $t_{\mathrm{ref}}$ is taken to be the latest time step available. 
It has been shown before that rescaling with respect to later and later time steps asymptotically approaches the analytically predicted scaling exponents \cite{PineiroOrioli:2015cpb}. When there is a perfectly self-similar evolution, one has 
\begin{align}
\Delta f(t, \bar{p}) \equiv f_{\mathrm{resc}}(t, \bar{p})-f\left(t_{\mathrm{ref}}, \bar{p}\right)=0,
\end{align}
however in general there are deviations due to e.g., statistical uncertainties and systematic deviations in our data. 
The best fit for the scaling exponents can be obtained by minimising these deviations, defined as 
\begin{align}
\chi^2(\alpha, \beta)=\frac{1}{n} \sum_{k=1}^{n} \frac{\int d(\log (\bar{p}))\left(\Delta f\left(t_k, \bar{p}\right) / f\left(t_{\text {ref }}, \bar{p}\right)\right)^2}{\int d(\log (\bar{p}))}.
\end{align}
The integration is done over $d(\log (\bar{p}))$ to ensure infrared momenta contribute more, and the upper momentum in computing the deviations is the highest momentum in the inverse particle cascade. 
The likelihood distribution function for the exponents $(\alpha,\beta)$ can then be defined as
\begin{align}
W(\alpha, \beta)=\frac{1}{\mathcal{N}} \exp \left[-\frac{\chi^2(\alpha, \beta)}{2 \chi^2(\bar{\alpha}, \bar{\beta})}\right],
\end{align}
where $\mathcal{N}$ is a normalisation constant such that $\int d \alpha d \beta W=1$. 
By integrating $W(\alpha, \beta)$ over one of the exponents, we obtain the marginal likelihood function for the other. 
Assuming that the marginal likelihood functions follow Gaussian distributions, we compute the standard deviations $\sigma_\alpha$ and $\sigma_\beta$, while the mean values remain $\bar{\alpha}$ and $\bar{\beta}$.
Consequently, the scaling exponents and their estimated errors are
\begin{align}
\alpha = \bar{\alpha} \pm \sigma_\alpha, \quad \beta = \bar{\beta} \pm \sigma_\beta.
\end{align}

\endgroup

\bibliography{bib}

\end{document}